\documentclass[aip,jcp,reprint,amsmath,amssymb]{revtex4-2}

\usepackage[utf8]{inputenc}
\usepackage[T1]{fontenc}
\usepackage{graphicx}
\usepackage{booktabs}
\usepackage{bm}
\usepackage{hyperref}
\usepackage{listings}
\usepackage{xcolor}

\setcitestyle{numbers,square}

\hypersetup{
    colorlinks=true,
    linkcolor=blue,
    citecolor=blue,
    urlcolor=blue
}

\begin{document}

\title{Candidate Open-Quantum-System Design Principles from Biological Magnetoreceptors to Biomimetic Spin Qubits: Subnormalized Dynamics and Candidate Control Strategies}

\author{Valentyna Sirenko}
\email{sirenko@ilt.kharkov.ua}
\thanks{ORCID: 0000-0002-1143-9911}
\affiliation{B. Verkin Institute for Low Temperature Physics and Engineering of the National Academy of Sciences of Ukraine, 47 Nauky Ave., Kharkiv 61103, Ukraine}

\date{\today}

\begin{abstract}
Living organisms and emerging biomimetic quantum sensors share a fundamental physical challenge: sustaining functional electron-spin coherence in warm, wet, and noisy environments. Photoinduced spin-correlated radical pairs (SCRPs)---exemplified by flavin--tryptophan ($\mathrm{FAD}^{\bullet -}\text{--}\mathrm{TrpH}^{\bullet +}$) intermediates in avian cryptochromes and DNA photolyases---operate as natural geomagnetic sensors at physiological temperatures ($300\,\mathrm{K}$) while serving as optically addressable singlet--triplet ($S\text{--}T_0$) molecular qubits. Rather than relying on cryogenic isolation, biological and biomimetic spin architectures operate in open, non-trace-preserving regimes where thermal spin relaxation ($T_1, T_2$) competes directly with irreversible, spin-selective chemical recombination ($k_S, k_T$). Here, we synthesize an integrated open-quantum-system framework that connects bottom-up molecular design with non-trace-preserving dynamical control. By mapping subnormalized density matrices onto a truncated Bloch cone ($\Vert\mathbf{r}\Vert \le r_0 \le 1$), we separate genuine spin decoherence from population filtering driven by asymmetric escape. Protein pockets, deuterated MOFs and $^{12}\mathrm{C}$-nanographene hosts can fix inter-radical separations near $r \approx 1.8\,\mathrm{nm}$ ($J \approx 0$), where the dipolar splitting ($\vert D\vert \approx 14\,\mathrm{MHz}$) mixes $T_0$ with $T_{\pm}$; whether this separation benefits $S\text{--}T_0$ operation or compass anisotropy requires full spin-Hamiltonian calculations, and it is not claimed to be optimal. These scaffolds motivate three candidate strategies, each with explicit conditions under which it would work: Zeno suppression of transitions between a specified subspace, conditional local filtering by an immobilized paramagnetic scavenger, and clock-transition operation. We distinguish established results from proposed biomimetic extensions and identify the trade-off between conditional state purity and surviving post-selected yield, establishing a roadmap for multi-spin bipartite modeling, Floquet--Lindblad vibrational driving, and room-temperature quantum sensing.
\end{abstract}


\maketitle

\begin{figure*}[t]
\centering
\includegraphics[width=\textwidth]{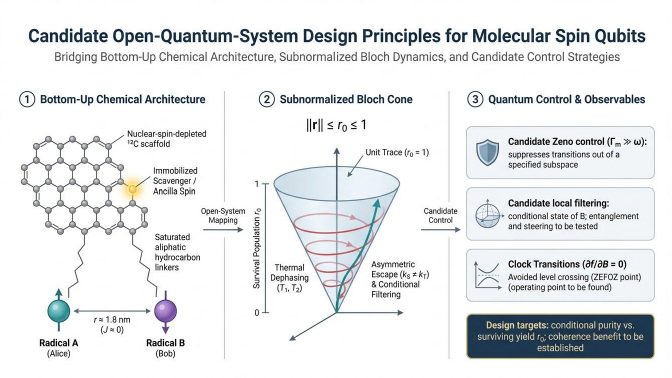}
\caption{\textbf{Candidate open-quantum-system design principles bridging biological and biomimetic molecular architecture, subnormalized spin dynamics, and active coherence support.} \textbf{(1) Bottom-Up Chemical Architecture:} A nuclear-spin-depleted $^{12}\mathrm{C}$ nanographene or MOF scaffold fixes a spin-correlated radical pair---Radical A (Alice) and Radical B (Bob)---at an inter-radical separation of $r \approx 1.8\,\mathrm{nm}$ ($J \approx 0$) via saturated aliphatic hydrocarbon linkers, positioned adjacent to an immobilized zigzag-edge $\pi$-radical scavenger/ancilla spin. \textbf{(2) Subnormalized Bloch Cone:} Open-system evolution with irreversible population loss ($r_0 = \mathrm{Tr}(\rho) \le 1$) maps the density matrix onto a truncated state cone ($\Vert\mathbf{r}\Vert \le r_0 \le 1$), contrasting inward thermal relaxation and dephasing ($T_1, T_2$, red spiral) against outward conditional purification driven by state-selective escape ($k_S \neq k_T$) and local scavenging (teal trajectory). \textbf{(3) Quantum Control \& Observables:} The three control concepts are presented as candidate strategies: Zeno suppression of transitions out of a specified subspace ($\Gamma_m \gg \omega$), candidate local filtering with conditional changes to the remote spin state, and clock-transition operation ($\partial f/\partial B = 0$, operating point to be found), targeting conditional purity versus surviving yield $r_0$ with coherence benefits to be established.}
\label{fig:graphical_abstract}
\end{figure*}

\section{Introduction: Sustaining Quantum Coherence from Biological Magnetoreceptors to Biomimetic Sensors}

A central question in quantum biology and molecular quantum technology is how functional quantum coherence survives in warm, wet, and noisy environments~\cite{Sirenko2026LTP,Bartolome2026,Mikheenko2026,Gassab2026,Babcock2026,Chen2025,Lambert2013}. Conventional solid-state quantum hardware relies on extreme cryogenic cooling, ultra-high vacuum, and rigid crystalline lattices to isolate discrete spin states from thermal phonons and magnetic noise. Living systems, by contrast, operate at physiological temperatures ($\sim 300\,\mathrm{K}$) amidst continuous molecular tumbling, solvent fluctuations, and dense nuclear-spin baths. Remarkably, evolutionary biology has converged on photoinduced spin-correlated radical pairs (SCRPs)---such as flavin adenine dinucleotide--tryptophan ($\mathrm{FAD}^{\bullet -}\text{--}\mathrm{TrpH}^{\bullet +}$) intermediates in avian cryptochromes and homologous DNA photolyases---predicted to maintain microsecond electron-spin phase coherence ($T_2$) to detect Earth's weak geomagnetic field ($\sim 50\,\mu\mathrm{T}$)~\cite{Sirenko2026LTP,Kominis2015,Gauger2011,Efimova2008,Lambert2013}.

For quantum biologists and synthetic chemists alike, translating nature's radical-pair blueprint into room-temperature quantum sensors and singlet--triplet ($S\text{--}T_0$) molecular qubits requires moving beyond closed, trace-preserving quantum mechanics~\cite{Sirenko2026LTP,Sirenko2026arXiv}. In realistic biomolecular and synthetic architectures, spin dynamics rarely conserve probability within a closed computational doublet. Photoinduced radical pairs undergo irreversible, spin-selective chemical recombination into singlet or triplet reaction products (at rates $k_S$ and $k_T$)~\cite{Fay2018,Tiersch2012,Jones2010}; optically addressed metal--organic complexes experience intersystem crossing; and surface-tethered molecular junctions undergo charge-transfer escape. When probability flows irreversibly out of the active spin manifold, the reduced density operator $\rho$ becomes subnormalized ($r_0 = \mathrm{Tr}(\rho) \le 1$), while environmental entanglement degrades state purity and increases von Neumann entropy, $S(\rho) = -\mathrm{Tr}(\rho \ln \rho)$~\cite{Sirenko2026arXiv}.

Rather than viewing irreversible chemical reactivity and environmental coupling solely as destructive sources of decoherence, open-quantum-system theory suggests that selective dissipation can, in suitable models, reshape and in some proposals support spin polarization and coherence~\cite{Sirenko2026LTP,Kattnig2017SciRep,Kattnig2017JPCB,Kominis2009,Sirenko2026arXiv}. Formulated within a completely positive Gorini--Kossakowski--Sudarshan--Lindblad (GKSL) master equation equipped with explicit absorbing product states~\cite{Fay2018,Tiersch2012,Sirenko2026arXiv}, state-selective escape maps the two-level density matrix onto a four-dimensional truncated Bloch cone ($\Vert\mathbf{r}\Vert \le r_0 \le 1$)~\cite{Sirenko2026arXiv}. Within this geometry, asymmetric recombination ($k_S \neq k_T$) generates a ``filtering'' trajectory that purifies the conditional spin polarization ($\mathbf{s} = \mathbf{r}/r_0$) of surviving radical pairs even in the complete absence of spin flips~\cite{Sirenko2026arXiv}. In spatially separated bipartite systems, local spin-selective reactions between Radical A (Alice) and a third paramagnetic scavenger---such as superoxide ($\mathrm{O}_2^{\bullet -}$) in biological tissues or an immobilized edge $\pi$-radical on a $^{12}\mathrm{C}$ nanographene scaffold---have been proposed as local spin-selective operations that could change the conditional state of Radical B (Bob)~\cite{Sirenko2026LTP,Kattnig2017SciRep,Kattnig2017JPCB}; whether and by how much they do so requires an explicit bipartite calculation (Sec.~\ref{sec:control}\,C).

Whereas our previous review~\cite{Sirenko2026LTP} surveyed biological radical-pair spin relaxation and material platforms, this perspective connects those architectures to the subnormalized Bloch-cone geometry derived in Ref.~\cite{Sirenko2026arXiv} and establishes explicit theoretical conditions for Zeno, scavenger-filtering, and clock-transition control (Fig.~\ref{fig:graphical_abstract}). Section~\ref{sec:chemical} examines how protein pockets, deuterated metal--organic frameworks (MOFs), and $^{12}\mathrm{C}$ nanographene lattices sculpt the underlying spin Hamiltonian (exchange $J(r)$, dipolar zero-field splitting $D(r)$, and hyperfine couplings). Section~\ref{sec:cone} introduces the subnormalized Bloch cone as a diagnostic framework to distinguish genuine spin decoherence from population filtering and ensemble barrier heterogeneity~\cite{Sirenko2026arXiv}. Section~\ref{sec:control} integrates three complementary candidate coherence-support mechanisms---ZEFOZ clock transitions~\cite{Shiddiq2016}, Quantum Zeno ``watchdog'' locking~\cite{Esteve2026,Kominis2009}, and local filtering in bipartite systems~\cite{Hu2016,Kattnig2017SciRep,Kattnig2017JPCB}---and discusses the conceptual trade-off between conditional state properties and surviving signal yield ($r_0$). Finally, Section~\ref{sec:roadmap} outlines the theoretical and experimental roadmap needed to realize scalable, room-temperature biomimetic quantum sensors.

\section{Bottom-Up Chemical Foundations: Sculpting Biological and Synthetic Spin Hamiltonians}
\label{sec:chemical}

\subsection{From Pauling Covalency to Superexchange and Topological Spin Rules}

Designing molecular architectures capable of hosting coherent spin states builds upon a direct theoretical lineage connecting classical coordination chemistry to modern magnetochemistry. Linus Pauling's valence-bond framework~\cite{Pauling1931,PaulingCoryell1936} first established how directional orbital overlap and metal--ligand covalency govern spin-state selection in biological paramagnetic cofactors such as iron-heme proteins. Building on crystal- and ligand-field descriptions, the Goodenough--Kanamori--Anderson (GKA) rules~\cite{Goodenough1955,Kanamori1959,Anderson1959} demonstrated how orbital occupancy, symmetry, and bridging angles dictate the sign and magnitude of magnetic superexchange ($H_{\mathrm{ex}} = -2J\,\mathbf{S}_1 \cdot \mathbf{S}_2$), contrasting $180^\circ$ antiferromagnetic ($J < 0$) pathways with $90^\circ$ ferromagnetic ($J > 0$) configurations. In purely organic $\pi$-conjugated frameworks, Ovchinnikov's rule~\cite{Ovchinnikov1978} and Lieb's theorem~\cite{Lieb1989} ($S = \vert N_A - N_B\vert / 2$) extend these localized valence-bond principles to bipartite honeycomb lattices, enabling the rational synthesis of topologically frustrated open-shell nanographenes such as $[3]$-triangulene and Clar's goblet homologues with robust high-spin ground states~\cite{Li2026}.

\subsection{Biological Prototypes vs. Synthetic Molecular Spin Architectures}

Drawing inspiration from natural metalloproteins, radical enzymes, and photosynthetic reaction centers, contemporary molecular spin platforms divide into three complementary chemical families~\cite{Sirenko2026LTP}:
\begin{itemize}
\item \textbf{Synthetic $d$- and $f$-Block Coordination Complexes:} Transition-metal and lanthanide complexes (e.g., $\mathrm{VO}^{2+}$, $\mathrm{Cu}^{2+}$, $\mathrm{HoW}_{10}$) leverage tunable ligand-field splitting and strong spin--orbit coupling to engineer well-isolated two-level qubits and multilevel high-spin qudit manifolds~\cite{Shiddiq2016}.
\item \textbf{Stable Organic Radicals \& Polyradical Nanographenes:} Systems such as trityl, nitroxide, and open-shell nanographene radicals exhibit weak spin--orbit coupling and long phase-memory times in nuclear-spin-depleted carbon frameworks~\cite{delRio2026,Li2026}.
\item \textbf{Photoinduced Spin-Correlated Radical Pairs (SCRPs):} Directly modeled on cryptochrome ($\mathrm{FAD}^{\bullet -}\text{--}\mathrm{TrpH}^{\bullet +}$) and DNA photolyase, donor--bridge--acceptor SCRPs enable rapid optical initialization into pure singlet or triplet states, built-in two-qubit dipolar/exchange coupling, and optically detected magnetic resonance (ODMR) readout~\cite{Sirenko2026LTP,GarciaRubio2026,Hamachi2026}.
\end{itemize}

\subsection{Scaffold Engineering: Distance Control ($r \approx 1.8\,\mathrm{nm}$) and Nuclear-Spin-Depleted Hosts}

In both biological cryptochromes and synthetic SCRP qubits, the inter-radical separation $r$ governs a critical trade-off between two competing electron--electron interactions~\cite{Efimova2008}. Isotropic exchange decays exponentially with distance as $J(r) = J_0 \exp(-\beta r)$, creating a singlet--triplet energy gap $\Delta E_{ST} = 2J(r)$ that blocks hyperfine-driven spin mixing at short separations ($r < 1.0\,\mathrm{nm}$). Conversely, magnetic dipole--dipole coupling scales as $D(r) \approx -78.0\,\mathrm{MHz}\cdot\mathrm{nm}^3 / r^3$, producing a zero-field splitting (ZFS) of $\vert D\vert \approx 13\text{--}15\,\mathrm{MHz}$ ($\sim 0.5\,\mathrm{mT}$) at the canonical biological separation of $r \approx 1.8\,\mathrm{nm}$~\cite{Efimova2008}. While this dipolar splitting is roughly ten times larger than Earth's geomagnetic field ($\sim 50\,\mu\mathrm{T}$, $1.4\,\mathrm{MHz}$)---lifting the degeneracy between $\vert T_0\rangle$ and $\vert T_{\pm}\rangle$ even at $B_0 = 0$---$r \approx 1.8\,\mathrm{nm}$ is a regime in which the exchange coupling is small ($J(r) \approx 0$), so that anisotropic $^{14}\mathrm{N}$ and $^{1}\mathrm{H}$ hyperfine couplings can drive singlet--triplet mixing~\cite{Sirenko2026LTP,Efimova2008}. $S\text{--}T_0$ qubit operation assumes $T_{\pm}$ is split off by a Zeeman field $\gg D$; at geomagnetic field the compass regime applies and $T_0\text{--}T_{\pm}$ mixing is strong. The dipolar term nevertheless mixes $\vert T_0\rangle$ with $\vert T_{\pm}\rangle$, so the effect of this separation on $S\text{--}T_0$ qubit operation and on compass anisotropy~\cite{Efimova2008} must be established with the full spin Hamiltonian (Sec.~\ref{sec:roadmap}\,A); $r \approx 1.8\,\mathrm{nm}$ is not claimed here to be an optimum.

To replicate this protein-pocket precision in solid-state devices while suppressing thermal vibrations $\delta r(t)$ and nuclear hyperfine noise, two host strategies stand out: (i) wide-bandgap, deuterated metal--organic frameworks (MOFs) and discrete metal--organic cages (MOCs) constructed from metal nodes ($\mathrm{Zn}^{2+}$, $\mathrm{Zr}^{4+}$) of predominantly spin-zero isotopes (natural $^{67}\mathrm{Zn}$ and $^{91}\mathrm{Zr}$ carry nuclear spin, and deuterium has $I=1$, so nuclear-spin noise is reduced rather than eliminated) that encapsulate donor--acceptor dyads at fixed distances and orientations for room-temperature ODMR~\cite{Hamachi2026}; and (ii) atomically precise spin-depleted $^{12}\mathrm{C}$ nanographene scaffolds with spin-0 or low-abundance-isotope edge terminations equipped with topological zigzag-edge $\pi$-radicals~\cite{Li2026}. When tethering photoexcited flavin chromophores onto nanographene hosts, saturated aliphatic or acetylenic spacers must be used to prevent rapid F\"orster resonance energy transfer (FRET) or photoinduced electron transfer (PET) quenching into the extended $\pi$-sheet.

\section{Subnormalized State Geometry: Separating Decoherence from Escape}
\label{sec:cone}

\subsection{The Truncated Bloch Cone and Enlarged-Space GKSL Dynamics}

Conventional Bloch equations assume a trace-preserving density matrix ($\mathrm{Tr}(\rho) = 1$) confined to a unit-radius Bloch cone cross-section ($r_0 = 1$). However, when a two-level manifold $\mathcal{H}_2 = \mathrm{span}\{\vert 0\rangle, \vert 1\rangle\}$ (such as the logical $\vert S\rangle\text{--}\vert T_0\rangle$ doublet) loses population irreversibly to chemical reaction products or trap states, its unnormalized block $\rho = P \rho_S P$ is parameterized by a four-component vector $\mathbf{v} = (r_0, r_x, r_y, r_z)^T$~\cite{Sirenko2026arXiv}:
\begin{equation} 
\rho = \frac{1}{2}(r_0 I + \mathbf{r} \cdot \bm{\sigma}), \qquad 0 \le r_0 = \mathrm{Tr}(\rho) \le 1, \qquad \Vert\mathbf{r}\Vert \le r_0.
\end{equation}
Rather than a fixed unit-trace slice, the physical state domain forms a four-dimensional truncated positive cone---the generalized molecular Bloch cone---whose cross-sectional radius shrinks linearly with the surviving population $r_0$~\cite{Sirenko2026arXiv}. By embedding orthogonal absorbing product states $\vert a_0\rangle, \vert a_1\rangle$ in an enlarged Hilbert space with jump operators $\sqrt{k_i}\,\vert a_i\rangle\langle i\vert$, tracing out the products yields a completely positive, trace-nonincreasing GKSL generator~\cite{Fay2018,Tiersch2012,Sirenko2026arXiv}:
\begin{multline}
\frac{d\rho}{dt} = -\frac{i}{\hbar}[H, \rho] + w_{10}\,\mathcal{D}[\vert 0\rangle\langle 1\vert]\rho \\
+ w_{01}\,\mathcal{D}[\vert 1\rangle\langle 0\vert]\rho + \frac{\gamma_\varphi}{2}\,\mathcal{D}[\sigma_z]\rho - \frac{1}{2}\{K, \rho\},
\end{multline}
where $K = k_0\vert 0\rangle\langle 0\vert + k_1\vert 1\rangle\langle 1\vert$ (or $k_S\vert S\rangle\langle S\vert + k_T\vert T_0\rangle\langle T_0\vert$) reproduces the Haberkorn reaction anticommutator~\cite{Fay2018,Tiersch2012,Sirenko2026arXiv}. Crucially, the symmetric escape rate $L = (k_0 + k_1)/2$ damps both transverse coherence components ($r_x, r_y$) alongside pure dephasing $\gamma_\varphi$, while the differential escape rate $l = (k_0 - k_1)/2$ couples population survival directly to longitudinal polarization ($dr_0/dt = -L r_0 - l r_z$)~\cite{Sirenko2026arXiv}.

\subsection{Population Filtering vs. Longitudinal Spin Relaxation}

For experimentalists measuring observables normalized to the surviving molecular ensemble---such as transient absorption, fluorescence, or post-selected EPR---the relevant quantity is the conditional Bloch polarization $\mathbf{s} = \mathbf{r}/r_0$ (for $r_0 > 0$), which obeys a nonlinear evolution equation even when the underlying master equation is linear~\cite{Sirenko2026arXiv}:
\begin{equation}
\frac{d\mathbf{s}}{dt} = \bm{\Omega} \times \mathbf{s} - \mathrm{diag}(\Gamma_\perp, \Gamma_\perp, \Gamma_1)\mathbf{s} + (b - l)\mathbf{e}_z + l s_z \mathbf{s}.
\end{equation}
Starting from the pure singlet of a radical pair, polarization filtering becomes relevant after $T_1$ or coherent mixing populates $T_0$; the unpolarized-mixture result is a limiting case. Here $\Gamma_1=w_{10}+w_{01}$, $b=w_{01}-w_{10}$, $L=(k_0+k_1)/2$, and $l=(k_0-k_1)/2$ for the basis and sign convention used in Eq. (2); the transverse rate of the conditional vector is $\Gamma_\perp=\Gamma_1/2+\gamma_\varphi$. The common loss rate $L$ cancels from the conditional equation for $\mathbf{s}$ (it still damps the unnormalized transverse components, at rate $\Gamma_\perp+L$), whereas the differential escape rate $l$ remains~\cite{Sirenko2026arXiv}. In the complete absence of internal spin flips ($\Gamma_1 = b = 0$) and coherent driving ($\bm{\Omega} = \mathbf{0}$), an initially unpolarized mixture evolves as $s_z(t) = -\tanh(l t)$~\cite{Sirenko2026arXiv}. Thus, selective depletion of one spin state enriches the polarization of the remaining ensemble, moving $\mathbf{s}$ outward toward the pure-state cone boundary ($\Vert\mathbf{s}\Vert \to 1$) without any true spin-lattice relaxation ($T_1$). Distinguishing this kinetic filtering effect from genuine $T_1$ recovery is essential to avoid misinterpreting reaction-driven polarization in radical pairs and molecular magnets~\cite{Sirenko2026arXiv}.

\subsection{Heterogeneous Ensembles and Barrier-Distribution Diagnostics}

In heterogeneous condensed-matter and biomolecular ensembles---such as proteins sampling multiple conformational substates or disordered magnetic clusters---macroscopic relaxation amplitudes $F(t)$ often deviate from single-exponential kinetics~\cite{Sirenko2026arXiv}. Averaging the diagonal population sector over a static distribution of local rates $g(\lambda)$ or activation barriers $f(E)$ yields completely monotone nonexponential decay curves characterized by a nonincreasing instantaneous logarithmic slope $h(t) = -d\ln F/dt = \langle\lambda\rangle_t$ (with $dh/dt \le 0$), where $\langle\lambda\rangle_t=\int\lambda\,g(\lambda)e^{-\lambda t}d\lambda\big/\!\int g(\lambda)e^{-\lambda t}d\lambda$ is the mean rate under the tilted weight~\cite{Sirenko2026arXiv}. For an exponential high-barrier tail $f(E) = E_b^{-1}\exp(-E/E_b)$, the late-time relaxation rate follows a power law $-\partial_t F \propto t^{-n(T)}$ whose exponent grows linearly with temperature, $n(T) = 1 + k_B T / E_b$~\cite{Sirenko2026arXiv}. Applying these monotonicity and scaling tests separates static structural heterogeneity from genuine single-molecule quantum coherence or collective many-body dynamics~\cite{Sirenko2026arXiv}.

\section{Active Coherence-Support Protocols in Biological and Biomimetic Platforms}
\label{sec:control}

\subsection{Hamiltonian Protection: Clock Transitions (ZEFOZ / Level Anticrossings)}

Environmental nuclear-spin baths and local magnetic fluctuations $\delta B(t)$ cause first-order frequency noise when a transition frequency $f=\Delta E/h$ has a nonzero field derivative. At a clock transition, also called a zero-first-order-Zeeman (ZEFOZ) point, the selected transition satisfies $\partial f/\partial B=0$ and its leading field sensitivity is second order, $\delta f\simeq \tfrac12(\partial^2 f/\partial B^2)(\delta B)^2$~\cite{Shiddiq2016}. Clock-transition protection has been demonstrated in molecular spin systems such as $\mathrm{HoW}_{10}$, where hyperfine and crystal-field interactions produce suitable level structures~\cite{Shiddiq2016}. A transition with $\partial f/\partial B = 0$ is insensitive to first-order field noise, but this is the same quantity a magnetometer reads out. ZEFOZ operation is therefore relevant for coherence storage or for reference transitions in a sensing protocol, not for the field-transduction step itself. For radical pairs, the existence and usefulness of a corresponding operating point must be established by diagonalizing the full spin Hamiltonian, including exchange, dipolar, and hyperfine terms, and evaluating the derivative for the particular transition and field orientation. A zero derivative should therefore not be assumed solely from the labels $S$ and $T_0$.

\subsection{Dissipative Protection: Quantum Zeno ``Watchdog'' Subspace Locking}

Spin-selective recombination can generate measurement-like back-action, but strong asymmetry by itself does not establish protection of an arbitrary coherent $S$--$T_0$ qubit. In the two-state model, the Haberkorn term $-\tfrac12\{K,\rho\}$ with $K=k_SP_S+k_TP_T$ damps the off-diagonal singlet--triplet element at rate $(k_S+k_T)/2$, while also depleting the two populations at different rates. Thus, for $k_S\gg k_T$, preferential survival of the triplet component must not be described as preservation of singlet--triplet coherence. A genuine quantum-Zeno statement requires a specified measured or monitored projector, a separation of measurement and coherent-coupling timescales (for example, $\Gamma_m\gg\omega$), and identification of the subspace whose transitions are suppressed. In that setting, the familiar scaling $k_{\rm leak}\propto\omega^2/\Gamma_m$ can apply in the appropriate strong-monitoring limit~\cite{Kominis2009,Jones2010}. The protected subspace and the surviving logical coherence must be calculated for the actual multilevel radical-pair Hamiltonian.

\subsection{Non-Local Purification: Conditional Quantum Steering via Scavengers}

A radical pair is naturally described in a bipartite space $\mathcal H_A\otimes\mathcal H_B$. A spin-selective reaction acting locally on Radical A can be represented, for a selected outcome, by a Kraus operator $M_A$; the corresponding unnormalized conditional state is $\widetilde\rho_{AB}'=(M_A\otimes I_B)\rho_{AB}(M_A^\dagger\otimes I_B)$, with outcome probability $p=\mathrm{Tr}(\widetilde\rho_{AB}')$. The normalized post-selected state is $\rho_{AB}'=\widetilde\rho_{AB}'/p$, and Bob's conditional state is $\rho_B'=\mathrm{Tr}_A\rho_{AB}'$. This operation can change Bob's conditional local state, but it does not permit signaling to Bob when the outcome at Alice is not communicated. Nor does a change in Bob's local Bloch-vector length by itself establish increased bipartite entanglement or EPR steering. Those claims require calculation of the post-selected two-qubit state and evaluation of the relevant entanglement or steering criterion.

For an unpolarized spin-$1/2$ scavenger $C$ reacting with Radical A at singlet and triplet rates $k_s$ and $k_t$, tracing over $C$ leaves a scalar loss operator proportional to the identity on $A$:
\begin{equation}
\mathrm{Tr}_C\!\left[\left(k_s P_S^{AC} + k_t P_T^{AC}\right)\left(\mathbb{1}_A \otimes \tfrac{1}{2}\mathbb{1}_C\right)\right] = \frac{k_s + 3k_t}{4}\,\mathbb{1}_A.
\end{equation}
For an unpolarized scavenger, the Haberkorn loss term acting on A is spin-independent after tracing over the scavenger; any effect on the pair then arises from coherent A--C coupling and the resulting relaxation-like dynamics~\cite{Kattnig2017SciRep,Kattnig2017JPCB}, not from conditional filtering. Spin-selective filtering of A requires a polarized or optically initialized scavenger (or a spin-dependent retained outcome), which must be specified together with its retention probability. Note also that interpreting Refs.~\cite{Kattnig2017SciRep,Kattnig2017JPCB} as local filtering is our reinterpretation of those results: those works demonstrated a magnetic-sensitivity gain from scavenging, not EPR steering.

For the Werner-state family $\rho_W(p)=p|\Psi^-\rangle\langle\Psi^-|+(1-p)I_4/4$, the concurrence is $C=\max[0,(3p-1)/2]$, so entanglement vanishes for $p\leq1/3$. Steering thresholds depend on the measurement scenario and criterion; the value $p=1/2$ applies to particular standard projective-measurement tests and must not be treated as a universal threshold. In particular, $C>0.25$ is not a general definition of EPR steerability. Radical-scavenger proposals are therefore best framed here as candidate local-filtering protocols. Their effect on Bob's conditional state, the concurrence of $\rho_{AB}'$, and any steering inequality must be computed separately using explicit scavenger jump operators and a complete bipartite master equation.

\subsection{Reaction-Yield Trade-Offs and a Baseline Two-Electron Simulation}

Integrating the subnormalized Bloch equations for a two-state singlet--triplet model with Hamiltonian $H = \frac{\hbar}{2}(\Omega \sigma_x + \delta \sigma_z)$, recombination rates $k_S, k_T > 0$, and total transverse decay rate $a = \frac{1}{2}(k_S + k_T) + \gamma_\varphi$ yields an exact closed-form expression for the integrated triplet reaction yield $\Phi_T = k_T \int_0^\infty p_T(t)\,dt$~\cite{Sirenko2026arXiv}:
\begin{equation}
w_{\mathrm{mix}} = \frac{\Omega^2 a}{2(a^2 + \delta^2)}, \qquad \Phi_T = \frac{k_T w_{\mathrm{mix}}}{k_S k_T + (k_S + k_T)w_{\mathrm{mix}}}.
\end{equation}
This analytical result reveals a crucial design principle for quantum biology: maximizing phase coherence time alone ($\gamma_\varphi \to 0$) is not universally optimal for chemical or magnetic yield~\cite{Sirenko2026arXiv}. While dephasing reduces $\Phi_T$ strictly at resonance ($\delta = 0$), away from resonance ($\delta \neq 0$) increasing the dephasing contribution to $a$ enhances $w_{\mathrm{mix}}$, and hence the triplet product yield, until $a = \vert\delta\vert$. Because $a\ge(k_S+k_T)/2$, this applies only if $(k_S+k_T)/2<\vert\delta\vert$~\cite{Sirenko2026arXiv}. Thus, moderate environmental noise can assist off-resonance spin conversion in biological magnetoreceptors.

\begin{figure}[t]
\centering
\includegraphics[width=\columnwidth]{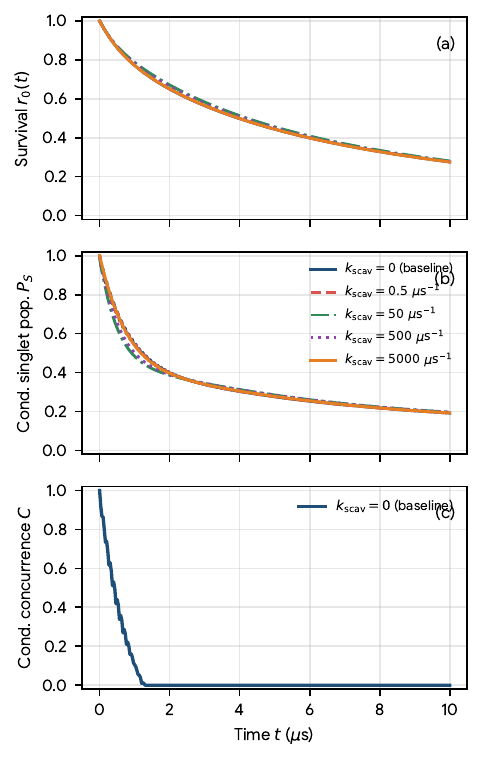}
\caption{\textbf{Baseline two-electron Lindblad simulation} (Appendix~\ref{app:python}; parameters in Table~\ref{tab:app_params}) for an initial pure singlet. (a) Survival probability $r_0(t)=\mathrm{Tr}\,\rho(t)$ across monitored singlet-projector rates $\Gamma_m \equiv k_{\mathrm{scav}} \in \{0,\,0.5,\,50,\,500,\,5000\}\,\mu\mathrm{s}^{-1}$. (b) Conditional singlet population $\mathrm{Tr}[P_S\rho]/r_0$ across the same $\Gamma_m$ sweep, illustrating Zeno suppression of $S \to T$ transitions when $\Gamma_m \gtrsim \omega$. (c) Baseline Wootters concurrence of the normalized surviving state $\rho/r_0$ for $k_{\mathrm{scav}}=0$ only, illustrating entanglement sudden death. The projector channel is not a local scavenger reaction on Radical A and defines no post-selected outcome.}
\label{fig:steering_benchmark}
\end{figure}

Fig.~\ref{fig:steering_benchmark} shows (i) baseline Haberkorn loss and sudden death of conditional concurrence, and (ii) the effect of a monitored singlet projector on $S$ population decay across $\Gamma_m \equiv k_{\mathrm{scav}}$. A slowdown appears only for $\Gamma_m$ comparable to or exceeding the coherent coupling, consistent with $k_{\mathrm{leak}} \propto \omega^2/\Gamma_m$; the weak-monitoring case ($k_{\mathrm{scav}} = 0.5\,\mu\mathrm{s}^{-1}$) reproduces the baseline. Monitoring also damps $S\text{--}T$ coherence at rate $\Gamma_m/2$, so Zeno protection of populations is not protection of coherence. The baseline neither supports nor excludes scavenger-mediated filtering, which requires an explicit local reaction operator on Radical A, a defined retained outcome, and its success probability (Sec.~\ref{sec:control}\,C and Appendix~\ref{app:benchmark}). No effective lifetime $T_{2,\mathrm{eff}}$ is quoted in this work.

\begin{table*}[t]
\caption{\textbf{Unified Open-Quantum-System Framework for Molecular \& Biological Spin Platforms.} Abbreviations: SMM, single-molecule magnet; ZFS, zero-field splitting ($D(r) \propto 1/r^3$); MOF, metal--organic framework; ODMR, optically detected magnetic resonance; GKSL, Gorini--Kossakowski--Sudarshan--Lindblad master equation.}
\label{tab:platforms}
\footnotesize
\begin{tabular*}{\textwidth}{@{\extracolsep{\fill}}p{2.4cm}p{2.4cm}p{2.7cm}p{3.2cm}p{3.2cm}p{2.2cm}}
\toprule
\textbf{Molecular Platform \& Scaffold} & \textbf{Reduced State Space \& Trace Behavior} & \textbf{Dominant Decoherence \& Escape Channels} & \textbf{Candidate Coherence-Support Mechanisms} & \textbf{Key Observables \& Operational Trade-Offs} & \textbf{Status} \\
\midrule
$d$- and $f$-Block Coordination Complexes (e.g., $\mathrm{VO}^{2+}$, $\mathrm{Cu}^{2+}$, $\mathrm{HoW}_{10}$) & 2-level qubit or multilevel qudit; trace-preserving ($r_0 = 1$) inside computational manifold. & $\bullet$ Spin--phonon coupling (direct, Raman, Orbach)\newline $\bullet$ Nuclear hyperfine bath\newline $\bullet$ First-order magnetic noise $\delta B(t)$ & $\bullet$ Rigid ligand geometry / static Jahn--Teller lock\newline $\bullet$ Metal--ligand covalency \& spin-zero donors ($^{12}\mathrm{C}, ^{16}\mathrm{O}, ^{32}\mathrm{S}$)\newline $\bullet$ Atomic clock transitions ($\partial f / \partial B = 0$) & $\bullet$ Observables: $T_1, T_2$, Rabi oscillations, pulsed EPR.\newline $\bullet$ Trade-off: Clock transitions suppress $\delta B$ sensitivity while parked, limiting active sensing. & Established (demonstrated in molecular qubits) \\
\midrule
Stable Organic Radicals \& Open-Shell Nanographenes (e.g., trityl, $[3]$-triangulene) & Spin-$1/2$ qubit or topological triplet ($S = \vert N_A - N_B\vert / 2$); trace-preserving ($r_0 = 1$). & $\bullet$ Weak spin--orbit coupling\newline $\bullet$ Residual edge-proton hyperfine noise\newline $\bullet$ Intermolecular dipolar crosstalk & $\bullet$ Bipartite $\pi$-topology (Ovchinnikov/Lieb rules)\newline $\bullet$ Spin-depleted $^{12}\mathrm{C}$ lattice with spin-0 or low-abundance-isotope terminations\newline $\bullet$ Saturated aliphatic spacers to prevent $\pi$-quenching & $\bullet$ Observables: Long $T_2$ at elevated temperatures, microwave resonator coupling.\newline $\bullet$ Trade-off: Weak spin--orbit coupling slows spin-selective optical readout. & Established (materials) / Proposed (SCRP integration) \\
\midrule
Photoinduced Spin-Correlated Radical Pairs (SCRPs) (e.g., $\mathrm{FAD}^{\bullet -}\text{--}\mathrm{TrpH}^{\bullet +}$ in cryptochrome or MOFs) & Subnormalized 2-level ($S\text{--}T_0$) or 4-level ($S, T_0, T_{\pm}$); trace-decreasing ($0 \le r_0 \le 1$) on truncated Bloch cone ($\Vert\mathbf{r}\Vert \le r_0 \le 1$). & $\bullet$ Irreversible spin-selective recombination ($k_S, k_T$)\newline $\bullet$ Dipolar ZFS $D(r) \propto 1/r^3$ \& thermal $\delta r(t)$ tumbling\newline $\bullet$ Anisotropic $^{14}\mathrm{N}/^{1}\mathrm{H}$ hyperfine fluctuations & $\bullet$ Distance tuning ($r \approx 1.8\,\mathrm{nm} \Rightarrow J(r) \approx 0$) in rigid protein or MOF/nanographene hosts\newline $\bullet$ Candidate clock transitions (storage or reference use; existence to be shown)\newline $\bullet$ Candidate Zeno control ($\Gamma_m \gg \omega$) \& detuning--dephasing balance ($a \approx \vert\delta\vert$) & $\bullet$ Observables: Triplet yield ($\Phi_T$), yield anisotropy ($\Delta\Phi_T$), ODMR contrast.\newline $\bullet$ Trade-off: Overly strong Zeno monitoring slows coherent gate rotations ($k_{\mathrm{eff}} \propto 1/\Gamma_m$). & Proposed / Untested (qubit control protocols) \\
\midrule
Scavenger-Coupled Bipartite SCRPs (Radical A + Radical B + Immobilized $\mathrm{O}_2^{\bullet -}$ or edge $\pi$-radical) & Enlarged GKSL / Lindblad space ($\mathcal{H}_A \otimes \mathcal{H}_B \otimes \mathcal{H}_{\mathrm{scav}}$); post-selected conditional state $\mathbf{s} = \mathbf{r}/r_0$. & $\bullet$ Local thermal dephasing on Bob ($T_2$)\newline $\bullet$ Entanglement sudden death ($p \le 1/3, C(\rho) \to 0$)\newline $\bullet$ Dipolar ZFS ($\vert D\vert \approx 14\,\mathrm{MHz}$) present at zero field, mixing $T_0$ and $T_{\pm}$ & $\bullet$ Local post-selection at Alice changes Bob's conditional state; bipartite entanglement and steering require separate tests\newline $\bullet$ Floquet--Lindblad control under periodic driving & $\bullet$ Observables: Conditional local polarization, beat contrast, bipartite concurrence, and steering inequalities (to be calculated separately).\newline $\bullet$ Trade-off: Post-selection reduces surviving signal; its probability must be calculated from the specified model. & Proposed / Untested (bipartite model needed) \\
\midrule
Heterogeneous Solid-State Ensembles (e.g., SMM crystals, manganites, defect ensembles) & Classical diagonal population sector ($r_x = r_y = 0$) averaged over static rate/barrier distribution $g(\lambda)$ or $f(E)$. & $\bullet$ Distributed activation barriers ($E_b$)\newline $\bullet$ Collective inter-cluster interactions\newline $\bullet$ Drive-dependent pinning potentials & $\bullet$ Monotonicity diagnostic ($h(t) = -d\ln F/dt$, $dh/dt \le 0$) to test static positive rate mixtures\newline $\bullet$ Temperature-exponent scaling ($n(T) = 1 + k_B T / E_b$) & $\bullet$ Observables: Nonexponential / algebraic magnetization decay $F(t)$, compliance peaks.\newline $\bullet$ Trade-off: Finite time windows cannot uniquely distinguish stretched-exponential from gamma-rate laws. & Established (diagnostic framework) \\
\bottomrule
\end{tabular*}
\end{table*}

\section{Open Challenges \& Roadmap for Ambient Biomimetic Quantum Hardware}
\label{sec:roadmap}

Translating biological and biomimetic spin-control principles into scalable, room-temperature quantum sensors and processors requires addressing four priority theoretical and experimental frontiers (summarized in Table~\ref{tab:roadmap}):

\subsection{Multi-Spin Bipartite Subnormalized Dynamics}

Current analytical treatments of the truncated Bloch cone project dynamics onto a two-level ($S\text{--}T_0$) doublet~\cite{Sirenko2026arXiv}. In realistic radical pairs at $r \approx 1.8\,\mathrm{nm}$, dipolar ZFS ($\vert D\vert \approx 14\,\mathrm{MHz}$) mixes $\vert T_0\rangle$ and $\vert T_{\pm}\rangle$ at geomagnetic fields~\cite{Efimova2008}, while reduced two-electron states after tracing over multi-nuclear hyperfine baths deviate from isotropic Werner states. Extending subnormalized GKSL generators to full 4-level ($S, T_0, T_{\pm}$) and 8-level (+ scavenger) spaces is needed to establish exact analytical bounds on entanglement sudden death and steering thresholds for the chosen measurement scenario.

\subsection{Non-Stationary Environments and Floquet--Lindblad Vibrational Control}

In soft protein pockets, MOFs, and tethered nanographenes, thermal fluctuations continuously modulate inter-radical distance $\delta r(t)$, introducing time-dependent noise in $J(r(t))$ and $D(r(t))$, while device readout applies periodic radiofrequency or microwave driving ($B_1 \cos \omega t$)~\cite{Hiscock2016,Smith2022}. Replacing static-rate models with thermodynamically consistent Floquet--Lindblad master equations will clarify how periodic driving balances against bath dissipation and scavenger-mediated steady-state purification.

\subsection{\textit{Ab Initio} Spin--Phonon Modeling and Standardized Benchmarking}

Moving beyond phenomenological relaxation rates requires integrating multireference electronic-structure calculations (DFT/CASSCF) with \textit{ab initio} spin--phonon coupling derivatives to predict hyperfine tensors and vibrational dephasing prior to synthesis. Concurrently, standardized benchmarking must report bare $T_1$ and $T_2$ alongside post-selected beat-contrast decay scales, surviving trace $r_0$, and operating temperatures.

\subsection{Device Integration and Experimental Separation of Filtering vs. Coherence Revival}

Coupling molecular ensembles or single molecules to superconducting resonators and optical waveguides introduces surface charge and vibrational noise~\cite{delRio2026}. Using wide-bandgap deuterated MOFs or $^{12}\mathrm{C}$ nanographene dyads tethered via insulating spacers to immobilized nitroxide or edge $\pi$-radical scavengers~\cite{Hamachi2026,Li2026}, pulsed EPR and ODMR spectroscopy near $S\text{--}T_-$ level anticrossings could test local-filtering effects and quantify the associated $r_0$ signal-to-noise trade-off.

\begin{table*}[htbp]
\caption{\textbf{Strategic Roadmap: Bridging Theory, Computation, and Experiment.}}
\label{tab:roadmap}
\footnotesize
\begin{tabular*}{\textwidth}{@{\extracolsep{\fill}}p{3.0cm}p{3.6cm}p{3.9cm}p{4.0cm}}
\toprule
\textbf{Priority Frontier} & \textbf{Core Bottleneck} & \textbf{Actionable Next Step} & \textbf{Target Benchmark / Deliverable} \\
\midrule
1. Multi-Spin Subnormalized Theory & Two-level ($S\text{--}T_0$) cone models omit $\vert T_{\pm}\rangle$ mixing and dipolar ZFS ($\vert D\vert \approx 14\,\mathrm{MHz}$). & Formulate 4-level and 8-level (+ scavenger) subnormalized GKSL generators. & Explicit conditional-state and steering-inequality calculations for the full bipartite model. \\
\midrule
2. Non-Stationary Floquet Dynamics & Static-rate models miss thermal $\delta r(t)$ scaffold vibrations and periodic RF/ODMR driving. & Implement thermodynamically consistent Floquet--Lindblad master equations. & Predictive maps of driven steady-state purity and $\Phi_T$ under ambient noise. \\
\midrule
3. \textit{Ab Initio} \& Ensemble Benchmarking & Phenomenological rates and ensemble barrier distributions ($E_b$) mask intrinsic coherence. & Couple CASSCF/DFT spin--phonon derivatives with monotonicity tests ($dh/dt \le 0$). & Standardized reporting of $(T_1, T_2, T_{2,\mathrm{eff}}, r_0)$ across candidate scaffolds. \\
\midrule
4. Device Integration \& Trade-Offs & Post-selection reduces signal ($r_0 < 1$); strong monitoring can suppress desired coherent transitions as well as leakage. & Test MOF- or nanographene-tethered SCRP--scavenger triads via pulsed EPR/ODMR at LACs. & Experimental separation of conditional filtering from intrinsic coherence changes at $300\,\mathrm{K}$. \\
\bottomrule
\end{tabular*}
\end{table*}

\section{Conclusions}

Biological magnetoreceptors and synthetic molecular spin qubits demonstrate that sustaining quantum coherence at ambient temperatures requires more than passive isolation from the environment. By uniting bottom-up chemical synthesis---locking inter-radical distances ($r \approx 1.8\,\mathrm{nm}$, $J \approx 0$) within nuclear-spin-depleted protein, MOF, or $^{12}\mathrm{C}$ nanographene scaffolds---with non-trace-preserving open-quantum-system control, irreversible reactivity can be analysed as a source of conditional population filtering rather than only as decoherence. Mapped onto the truncated Bloch cone ($\Vert\mathbf{r}\Vert \le r_0 \le 1$), asymmetric recombination provides conditional population filtering of the surviving ensemble, while Zeno control, scavenger-mediated local filtering, and ZEFOZ operation offer distinct candidate control strategies whose benefits must be established for each specified Hamiltonian and measurement model. Advancing multi-spin Floquet--Lindblad theory alongside \textit{ab initio} spin--phonon benchmarking will transform these candidate design principles into practical, room-temperature molecular quantum sensors and information processors.

\begin{acknowledgments}
Gratefully acknowledging Prof.~Juan Bartolom\'e and Dr.~Eugen Belyaev for fruitful discussions. Funding by NASU grant 0122U001501 is acknowledged.
\end{acknowledgments}

\section*{Author Declarations}

\noindent\textbf{Author Contributions:} V.S. conceived the perspective framework, performed the theoretical synthesis, designed the figures, and wrote the manuscript.

\noindent\textbf{Conflict of Interest:} The author declares no competing financial or non-financial interests.

\noindent\textbf{Data Availability:} No new experimental datasets were generated or analyzed in this perspective article. All conceptual models and literature benchmarks discussed are cited within the reference list. The reproducible Python simulation code used to generate Fig. 2 and the accompanying Supplementary Information are provided as arXiv ancillary files.

\appendix

\section{Benchmark Subnormalized GKSL Model and Simulation Parameters}
\label{app:benchmark}

The two-level subnormalized equation below describes singlet--triplet evolution with spin-selective loss and dephasing. It does not, by itself, describe a local reaction on Radical A in a bipartite $\mathcal H_A\otimes\mathcal H_B$ space and therefore cannot substantiate a scavenger-induced change in Bob's conditional state, concurrence, or steering. No quantitative scavenger simulation is claimed in this version.

We use
\begin{equation}
\frac{d\rho}{dt}=-\frac{i}{\hbar}[H_{\rm eff},\rho]
+\frac{\gamma_\varphi}{2}\mathcal D[\sigma_z]\rho
-\frac12\{K,\rho\},
\end{equation}
where $\mathcal D[O]\rho=O\rho O^\dagger-\tfrac12\{O^\dagger O,\rho\}$,
$H_{\rm eff}=\tfrac{\hbar}{2}(\omega_{\rm beat}\sigma_x+\delta\sigma_z)$, and
$K=k_S|S\rangle\langle S|+k_T|T_0\rangle\langle T_0|$.
This is a reduced two-state phenomenological model. A future quantitative steering calculation must replace it with a complete bipartite generator, specify the scavenger and recombination jump operators, define the retained measurement outcome, and report the conditional normalization probability. The observable must also be stated unambiguously: for an initial pure singlet, $\langle S|\rho(0)|T_0\rangle=0$, so a curve that starts at unity cannot represent $|\rho_{ST}(0)|/\mathrm{Tr}\rho(0)$. Fig.~\ref{fig:steering_benchmark} accordingly plots survival, conditional singlet population and conditional concurrence from the baseline code of Appendix~\ref{app:python}, not an off-diagonal coherence or a phenomenological envelope.
\begin{table}[t]
\caption{\textbf{Parameters of the baseline simulation in Fig.~\ref{fig:steering_benchmark}.} Illustrative inputs, not a fit to a specific molecule. $A_A$ and $A_B$ are effective local $z$-field terms, not hyperfine tensors; $T_{2,\rm input}$ is the pure-dephasing input.}
\label{tab:app_params}
\begin{ruledtabular}
\begin{tabular}{lll}
Parameter & Value & Note \\
\hline
$\rho(0)$ & $\vert S\rangle\langle S\vert$ & pure singlet \\
$B_0$ & $1.4\,\mathrm{MHz}$ & field angle $\theta=\pi/4$ \\
$A_A$, $A_B$ & $2.2$, $0.4\,\mathrm{MHz}$ & effective local fields \\
$J$ & $0.05\,\mathrm{MHz}$ & exchange \\
$D$ & $14.0\,\mathrm{MHz}$ & axial ZFS \\
$k_S$, $k_T$ & $0.35$, $0.02\,\mu\mathrm{s}^{-1}$ & Haberkorn rates \\
$T_1$ & $12.0\,\mu\mathrm{s}$ & infinite-temperature flips \\
$T_{2,\rm input}$ & $1.5\,\mu\mathrm{s}$ & local pure dephasing \\
$k_{\rm scav}$ & $0, 0.5, 50, 500, 5000\,\mu\mathrm{s}^{-1}$ & singlet-projector monitoring \\
\end{tabular}
\end{ruledtabular}
\end{table}

\section{Two-Electron Lindblad Implementation}
\label{app:python}

A reproducible baseline implementation of the effective two-electron model is
provided as ancillary Python source (arXiv ancillary file) and described in the separate
Supplementary Information (Sec.~S1). The code constructs the singlet and
triplet projectors, the effective Zeeman, local-field, exchange, and axial
zero-field-splitting terms, Haberkorn spin-selective loss, and phenomenological
local relaxation and dephasing channels. It propagates the subnormalized
density operator and evaluates survival probability, conditional singlet and
triplet populations, local Bloch vectors, and Wootters concurrence of the
normalized surviving state.

The optional jump operator
$L_{\mathrm{scav}}=\sqrt{k_{\mathrm{scav}}}P_S$ represents
singlet-projector dephasing/monitoring only. It is not a local reaction
operator on Radical A, does not specify a retained post-selection outcome, and
does not establish conditional steering of Radical B. The implementation is
therefore a baseline Liouvillian model, not a completed scavenger-steering
calculation. The complete executable source is supplied as
\texttt{SCRP\_Lindblad\_Baseline.py}; running
\texttt{python SCRP\_Lindblad\_Baseline.py fig2.pdf} regenerates
Fig.~\ref{fig:steering_benchmark}. Installation instructions are in the
Supplementary Information. No increase of the conditional coherence or
entanglement lifetime is observed from the projector channel, and no
$T_{2,\mathrm{eff}}$ is inferred from this code.
\twocolumngrid
\footnotesize
\bibliographystyle{apsrev4-2}
\bibliography{references}

@article{Sirenko2026LTP,
  author  = {Sirenko, Valentyna and Bartolom{\'e}, Juan},
  title   = {Biomimetic engineering: Spin relaxation in flavin radical pairs for singlet--triplet qubits and Quantum Zeno control},
  journal = {Low Temp. Phys.},
  year    = {2026},
  volume  = {52},
  number  = {7},
  pages   = {760--786},
  doi     = {10.1063/10.0044249}
}

@article{GarciaRubio2026,
  author  = {Garc{\'i}a-Rubio, In{\'e}s and Mart{\'i}nez-J{\'u}lvez, Marta and Medina, Milagros and Mart{\'i}nez, Jes{\'u}s I.},
  title   = {Flavodoxin: A platform for characterizing the hyperfine interactions of the neutral semiquinone state},
  journal = {Low Temp. Phys.},
  year    = {2026},
  volume  = {52},
  number  = {7},
  pages   = {751--759},
  doi     = {10.1063/10.0044248}
}

@article{Esteve2026,
  author        = {Esteve, J. G. and Falceto, Fernando},
  title         = {The Zeno effect in a quantum computer},
  journal       = {Low Temp. Phys.},
  year          = {2026},
  volume        = {52},
  number        = {7},
  pages         = {875--885},
  doi           = {10.1063/10.0044349},
  eprint        = {2402.03371},
  archivePrefix = {arXiv},
  primaryClass  = {quant-ph}
}

@article{delRio2026,
  author  = {del Rio, C. and Gimeno, I. and Mart{\'i}nez-P{\'e}rez, M. J. and Zueco, D. and Luis, F.},
  title   = {Microwave transmission and dynamical response of organic free-radical spin ensembles coupled to superconducting resonators},
  journal = {Low Temp. Phys.},
  year    = {2026},
  volume  = {52},
  number  = {7},
  pages         = {865--874},
  doi     = {10.1063/10.0044346}
}

@article{Mikheenko2026,
  author  = {Mikheenko, P.},
  title   = {Artificial quantum brain: A bold proposal},
  journal = {Low Temp. Phys.},
  year    = {2026},
  volume  = {52},
  number  = {7},
  pages         = {808--812},
  doi     = {10.1063/10.0044252}
}

@article{Bartolome2026,
  author  = {Sirenko, Valentyna and Bartolom{\'e}, Juan}, 
  title   = {The paradigm of magnetic molecule in quantum matter: Slow molecular spin relaxation},
  journal = {Low Temp. Phys.},
  year    = {2024},
  volume  = {50},
  number  = {6},
  pages   = {431-445},
  doi     = {10.1063/10.0026056}
}

@article{Fay2018,
  author        = {Fay, Thomas P. and Lindoy, Lachlan P. and Manolopoulos, David E.},
  title         = {Spin-selective electron transfer reactions of radical pairs: Beyond the Haberkorn master equation},
  journal       = {J. Chem. Phys.},
  year          = {2018},
  volume        = {149},
  number        = {6},
  pages         = {064107},
  doi           = {10.1063/1.5041520},
  eprint        = {1808.03211},
  archivePrefix = {arXiv},
  primaryClass  = {physics.chem-ph}
}

@article{Tiersch2012,
  author        = {Tiersch, Markus and Steiner, Ulrich E. and Popescu, Sandu and Briegel, Hans J.},
  title         = {Open quantum system approach to the modeling of spin recombination reactions},
  journal       = {J. Phys. Chem. A},
  year          = {2012},
  volume        = {116},
  number        = {16},
  pages         = {4020--4028},
  doi           = {10.1021/jp209196a},
  eprint        = {1104.3883},
  archivePrefix = {arXiv},
  primaryClass  = {quant-ph}
}

@article{Jones2010,
  author        = {Jones, Jonathan A. and Hore, P. J.},
  title         = {Spin-selective reactions of radical pairs act as quantum measurements},
  journal       = {Chem. Phys. Lett.},
  year          = {2010},
  volume        = {488},
  number        = {1--3},
  pages         = {90--93},
  doi           = {10.1016/j.cplett.2010.01.063},
  eprint        = {0910.4272},
  archivePrefix = {arXiv},
  primaryClass  = {quant-ph}
}

@article{Hiscock2016,
  author        = {Hiscock, Hamish G. and Kattnig, Daniel R. and Manolopoulos, David E. and Hore, P. J.},
  title         = {Floquet theory of radical pairs in radiofrequency magnetic fields},
  journal       = {J. Chem. Phys.},
  year          = {2016},
  volume        = {145},
  number        = {12},
  pages         = {124117},
  doi           = {10.1063/1.4963793},
  eprint        = {1610.00490},
  archivePrefix = {arXiv},
  primaryClass  = {physics.chem-ph}
}

@article{Smith2022,
  author  = {Smith, Luke D. and Chowdhury, Farhan T. and Peasgood, I. and Dawkins, N. and Kattnig, Daniel R.},
  title   = {Driven radical motion enhances cryptochrome magnetoreception: Toward live quantum sensing},
  journal = {J. Phys. Chem. Lett.},
  year    = {2022},
  volume  = {13},
  number  = {45},
  pages   = {10500--10506},
  doi     = {10.1021/acs.jpclett.2c02840}
}

@article{Hu2016,
  author        = {Hu, Xueyuan and Milne, Antony and Zhang, Byungsook and Fan, Heng},
  title         = {Quantum coherence of steered states},
  journal       = {Sci. Rep.},
  year          = {2016},
  volume        = {6},
  pages         = {19365},
  doi           = {10.1038/srep19365},
  eprint        = {1507.02358},
  archivePrefix = {arXiv},
  primaryClass  = {quant-ph}
}

@article{Kominis2015,
  author        = {Kominis, I. K.},
  title         = {The radical-pair mechanism as a paradigm for the emerging science of quantum biology},
  journal       = {Mod. Phys. Lett. B},
  year          = {2015},
  volume        = {29},
  number        = {Supp. 1},
  pages         = {1530013},
  doi           = {10.1142/S0217984915300136},
  eprint        = {1512.00450},
  archivePrefix = {arXiv},
  primaryClass  = {quant-ph}
}

@article{Gauger2011,
  author        = {Gauger, Erik M. and Rieper, Elisabeth and Morton, John J. L. and Benjamin, Simon C. and Vedral, Vlatko},
  title         = {Sustained quantum coherence and entanglement in the avian compass},
  journal       = {Phys. Rev. Lett.},
  year          = {2011},
  volume        = {106},
  number        = {4},
  pages         = {040503},
  doi           = {10.1103/PhysRevLett.106.040503},
  eprint        = {0906.3725},
  archivePrefix = {arXiv},
  primaryClass  = {quant-ph}
}

@article{Efimova2008,
  author  = {Efimova, Olga and Hore, P. J.},
  title   = {Role of exchange and dipolar interactions in the radical pair model of the avian magnetic compass},
  journal = {Biophys. J.},
  year    = {2008},
  volume  = {94},
  number  = {5},
  pages   = {1565--1574},
  doi     = {10.1529/biophysj.107.119362}
}

@article{Kattnig2017SciRep,
  author  = {Kattnig, Daniel R. and Hore, P. J.},
  title   = {The sensitivity of a radical pair compass magnetoreceptor can be sharply amplified by radical scavengers},
  journal = {Sci. Rep.},
  year    = {2017},
  volume  = {7},
  pages   = {11640},
  doi     = {10.1038/s41598-017-09914-7}
}

@article{Kattnig2017JPCB,
  author  = {Kattnig, Daniel R.},
  title   = {Radical-pair-based magnetoreception amplified by radical scavenging: Resilience to spin relaxation},
  journal = {J. Phys. Chem. B},
  year    = {2017},
  volume  = {121},
  number  = {44},
  pages   = {10215--10227},
  doi     = {10.1021/acs.jpcb.7b07672}
}

@article{Kominis2009,
  author        = {Kominis, I. K.},
  title         = {Quantum Zeno effect explains magnetic-sensitive radical-ion-pair reactions},
  journal       = {Phys. Rev. E},
  year          = {2009},
  volume        = {80},
  number        = {5},
  pages         = {056115},
  doi           = {10.1103/PhysRevE.80.056115},
  eprint        = {0806.0739},
  archivePrefix = {arXiv},
  primaryClass  = {quant-ph}
}

@article{Shiddiq2016,
  author  = {Shiddiq, Muhandis and Komijani, Dorsa and Duan, Yan and Gaita-Ari{\~n}o, Alejandro and Coronado, Eugenio and Hill, Stephen},
  title   = {Enhancing coherence in molecular spin qubits via atomic clock transitions},
  journal = {Nature},
  year    = {2016},
  volume  = {531},
  number  = {7594},
  pages   = {348--351},
  doi     = {10.1038/nature16984}
}

@article{Hamachi2026,
  author  = {Hamachi, T. and Huang, Y. and Eckvahl, H. J. and Carella, A. and Peinkofer, K. R. and Young, R. M. and Krzyaniak, M. D. and Ito, T. and Kurashige, Y. and Wasielewski, M. R. and Yabuki, R. and Yanai, N.},
  title   = {Sublevel-selective electron spin hyperpolarization of triplet radical pairs in metal--organic frameworks},
  journal = {Nat. Commun.},
  year    = {2026},
  volume  = {17},
  pages   = {10185},
  doi     = {10.1038/s41467-026-79262-6}
}

@article{Li2026,
  author        = {Li, E. and Kumar, M. and Peng, X. and Shen, T. and Soler-Polo, D. and Wang, Y. and Teng, Y. and Zhang, H. and Su, J. and Song, S. and Wu, J. and Jel{\'i}nek, P. and Lu, J.},
  title         = {Rationally designed polyradical nanographenes with strong spin entanglement and perturbation resilience via Clar's goblet extension},
  journal       = {Nat. Synth.},
  year          = {2026},
  volume        = {5},
  pages         = {989--998},
  doi           = {10.1038/s44160-026-01052-1},
  eprint        = {2506.05181},
  archivePrefix = {arXiv},
  primaryClass  = {cond-mat.mes-hall}
}

@article{Gassab2026,
  author        = {Gassab, L. and Adams, B. and Goolam Hossen, Y. H. and Hassasfar, A. and Pusuluk, O. and Murugan, N. J. and Kominis, I. K. and M{\"u}stecapl{\i}o{\u{g}}lu, {\"O}. E. and Petruccione, F. and Craddock, T. J. A.},
  title         = {Quantum in biology, quantum for biology, and biology for quantum},
  journal       = {Adv. Phys.: X},
  year          = {2026},
  volume        = {11},
  number        = {1},
  pages         = {2753868},
  doi           = {10.1080/23746149.2026.2753868},
  eprint        = {2605.00205},
  archivePrefix = {arXiv},
  primaryClass  = {quant-ph}
}

@book{Babcock2026,
  author        = {Babcock, Nathan S. and Babcock, B. N.},
  title         = {Physical Principles of Quantum Biology},
  publisher     = {World Scientific},
  address       = {Singapore},
  year          = {2026},
  doi           = {10.1142/14827},
  eprint        = {2503.11747},
  archivePrefix = {arXiv},
  primaryClass  = {physics.bio-ph}
}

@misc{Chen2025,
  author        = {Chen, R.-H. and Dong, J. and Yang, W. and Ai, Q. and Long, G.-L.},
  title         = {Quantum biology, quantum simulation and quantum coherent devices},
  year          = {2025},
  eprint        = {2511.14363},
  archivePrefix = {arXiv},
  primaryClass  = {quant-ph},
  doi           = {10.48550/arXiv.2511.14363}
}

@article{Lambert2013,
  author        = {Lambert, Neill and Chen, Yueh-Nan and Cheng, Yuan-Chung and Li, Che-Ming and Chen, Guang-Yin and Nori, Franco},
  title         = {Functional quantum biology in photosynthesis and magnetoreception},
  journal       = {Nat. Phys.},
  year          = {2013},
  volume        = {9},
  number        = {1},
  pages         = {10--18},
  doi           = {10.1038/nphys2474},
  eprint        = {1205.0883},
  archivePrefix = {arXiv},
  primaryClass  = {quant-ph}
}

@misc{Sirenko2026arXiv,
  author        = {Sirenko, Valentyna},
  title         = {Generalized Bloch dynamics of dissipative two-level systems in molecular and condensed matter physics},
  year          = {2026},
  eprint        = {2612.22077},
  archivePrefix = {arXiv},
  primaryClass  = {cond-mat.mes-hall},
  doi           = {10.48550/arXiv.2612.22077}
}

@article{Pauling1931, author={L. Pauling}, title={The nature of the chemical bond. Application of results obtained from the quantum mechanics and from a theory of paramagnetic susceptibility to the structure of molecules}, journal={J. Am. Chem. Soc.}, volume={53}, pages={1367}, year={1931}}

@article{PaulingCoryell1936,
  author  = {Pauling, Linus and Coryell, Charles D.},
  title   = {The Magnetic Properties and Structure of Hemoglobin, Oxyhemoglobin and Carbonmonoxyhemoglobin},
  journal = {Proc. Natl. Acad. Sci. U.S.A.},
  year    = {1936},
  volume  = {22},
  number  = {4},
  pages   = {210--216},
  doi     = {10.1073/pnas.22.4.210}
}

@article{Goodenough1955, author={J. B. Goodenough}, title={Theory of the role of covalence in the perovskite-type manganites [La,M(II)]MnO3}, journal={Phys. Rev.}, volume={100}, pages={564}, year={1955}, doi={10.1103/PhysRev.100.564}}

@article{Kanamori1959, author={J. Kanamori}, title={Superexchange interaction and symmetry properties of electron orbitals}, journal={J. Phys. Chem. Solids}, volume={10}, pages={87}, year={1959}}

@article{Anderson1959, author={P. W. Anderson}, title={New approach to the theory of superexchange interactions}, journal={Phys. Rev.}, volume={115}, pages={2}, year={1959}, doi={10.1103/PhysRev.115.2}}

@article{Ovchinnikov1978, author={A. A. Ovchinnikov}, title={Multiplicity of the ground state of large alternant organic molecules with conjugated bonds}, journal={Theor. Chim. Acta}, volume={47}, pages={297}, year={1978}}

@article{Lieb1989, author={E. H. Lieb}, title={Two theorems on the Hubbard model}, journal={Phys. Rev. Lett.}, volume={62}, pages={1201}, year={1989}, doi={10.1103/PhysRevLett.62.1201}}

\end{document}